\documentclass[aps,prl,reprint,twocolumn,superscriptaddress,floatfix,nofootinbib,longbibliography]{revtex4-2}
\usepackage[utf8]{inputenc}
\DeclareUnicodeCharacter{2009}{\,}
\usepackage{epsfig, color, dsfont, upgreek, physics}
\usepackage{amsfonts}
\usepackage{mathrsfs}
\usepackage{mathtools}
\usepackage{bbold}
\usepackage{comment}
\usepackage{braket}
\usepackage{cancel}
\usepackage{lipsum}
\usepackage{soul}
\usepackage{graphicx}
\usepackage{bm}

\usepackage[bookmarks=true,colorlinks,linkcolor=OrangeRed,urlcolor=NavyBlue,citecolor=RoyalBlue]{hyperref}
\usepackage[capitalise]{cleveref}
\Crefname{figure}{Fig.}{Figs.}
\Crefname{section}{Sec.}{Secs.}
\usepackage[dvipsnames]{xcolor}
\usepackage[inline]{enumitem}
\setlist[enumerate]{label=(\roman*)}
\usepackage{cmds}
\graphicspath{{figures/}}
\usepackage{stackengine, scalerel}

\def\cmp{\mathbin{\ThisStyle{\ensurestackMath{\abovebaseline[-\dimexpr1.1pt+0.55\LMpt]{%
  \stackunder[-\dimexpr1pt+2.5\LMpt]{\color{darkgreen}\SavedStyle-}{%
  \color{red}\SavedStyle+}}}}}}
\definecolor{boxback}{HTML}{FFF8B5}
\definecolor{applegreen}{rgb}{0, 0.5, 0.0}
\definecolor{smoothred}{HTML}{C5232F}
\definecolor{mygreen}{rgb}{0,0.5,0}
\definecolor{myblue}{rgb}{0,0,0.75}
\newcommand{\tstar}{\ttheta^{*}}

\usepackage{orcidlink}
\newcommand{\orcidPietro}{\orcidlink{0000-0001-5279-7064}}
\newcommand{\orcidGiovanni}{\orcidlink{0000-0002-9073-8978}}
\newcommand{\orcidEmil}{\orcidlink{0009-0002-4072-2801}}
\newcommand{\orcidLena}{\orcidlink{0000-0001-5022-9506}}
\newcommand{\DFA}{\affiliation{Dipartimento di Fisica e Astronomia "G. Galilei", Università di Padova, I-35131 Padova, Italy}}
\newcommand{\PQTC}{\affiliation{Padua Quantum Technologies Research Center (Padua QTech), Università di Padova, I-35131 Padova, Italy}}
\newcommand{\INFNPD}{\affiliation{Istituto Nazionale di Fisica Nucleare (INFN), Sezione di Padova, I-35131 Padova, Italy}}
\newcommand{\MPQ}{\affiliation{Max Planck Institute of Quantum Optics, 85748 Garching, Germany}}
\newcommand{\MCQST}{\affiliation{Munich Center for Quantum Science and Technology (MCQST), 80799 Munich, Germany}}
\newcommand{\TRA}{\affiliation{Transdisciplinary Research Area "Building Blocks of Matter and Fundamental Interactions" (TRA Matter) and Helmholtz Institute for Radiation and Nuclear Physics (HISKP), University of Bonn, 53115 Bonn, Germany}}
\makeatletter
\AtBeginDocument{%
  \def\selectlanguage#1{}%
  \def\otherlanguage#1{}%
}
\makeatother
\begin{document}
\title{Simulating (3+1)D SU(2) Hamiltonian lattice gauge theory with a topological \texorpdfstring{$\theta$}{theta}-term}
\author{Giovanni Cataldi~\orcidGiovanni}\email{giovanni.cataldi@mpq.mpg.de}
\MPQ\MCQST
\author{Emil Otis Rosanowski~\orcidEmil}\TRA
\author{Pietro Silvi~\orcidPietro}\DFA \PQTC \INFNPD
\author{Lena Funcke~\orcidLena}\TRA

\begin{abstract}
    We numerically study the topological $\theta$-term in (3+1)D pure SU(2) Yang--Mills theory using a sign-problem-free Hamiltonian lattice formulation, exact diagonalization on a single periodic cube, and minimal field truncation.
    At strong coupling, the ground state changes from the electric vacuum to winding flux loops at a truncation-dependent level crossing, followed by further crossings, all visible in the electric flux, magnetic energy, and topological charge.
    We also analyze the entanglement entropy to assess prospects for tensor-network and quantum-computing studies at larger volumes.
\end{abstract}
\maketitle
\paragraph{Introduction.}
Non-Abelian gauge theories describe the Standard Model's strong and electroweak interactions.
While Quantum Chromodynamics (QCD), the non-Abelian gauge theory of the strong force, is asymptotically free at high energies and amenable to perturbative treatment~\cite{Heinrich2025PerturbativeQCD}, the low-energy hadronic regime is intrinsically strongly coupled and demands non-perturbative methods.
Lattice gauge theories (LGTs)~\cite{Kogut1979IntroductionLatticeGauge, Rothe2012LatticeGaugeTheories} are the standard non-perturbative approach: their Monte Carlo (MC) simulations have determined the hadronic spectrum~\cite{Aoki2020FLAGReview2019}, studied confinement \cite{Wilson1974ConfinementQuarks, Kogut1983LatticeGaugeTheory, Gupta1998IntroductionLatticeQCD} and chiral symmetry breaking~\cite{Kogut1982ScalesChiralSymmetry, Gottlieb1987ChiralsymmetryBreakingLattice, Alford1999ColorflavorLockingChiral, Mitter2015ChiralSymmetryBreaking}.
However, MC methods suffer from the sign problem, which challenges simulations of theories with complex or non-positive Boltzmann weights, a class that includes topological terms, finite-density phases, and real-time dynamics \cite{Loh1990SignProblemNumerical, Troyer2005ComputationalComplexityFundamental, Gattringer2016ApproachesSignProblem}.

This limitation of MC methods is critical for studying topological terms in $(3\!+\!1)$D non-Abelian gauge theories, such as the $\theta$-term of QCD, which is at the origin of one of the long-standing puzzles of the Standard Model.
Although this term violates the combined symmetry of charge conjugation and parity (CP), no CP violation has been observed in the strong interaction so far.
Experimental bounds on the neutron electric dipole moment~\cite{Crewther1979ChiralEstimateElectric, Abel2020MeasurementPermanentElectric} constrain the  $\theta$-term coefficient to $\theta \lesssim 10^{-10}$, creating a fine-tuning problem known as the strong CP problem.
This puzzle motivated extensive model building beyond the Standard Model~\cite{Hook2018TASILecturesStrong} and numerous lattice QCD studies of proposed solutions~\cite{Borsanyi2016CalculationAxionMass, Dragos2021ConfirmingExistenceStrong, Aoki2020FLAGReview2019, Alexandrou2020RulingOutMassless}.
In parallel, several analytical works have explored the $\theta$-term properties in (3+1)D Abelian
\cite{Cardy1982PhaseStructureZp, Cardy1982DualityThetaParameter, Honda2020TopologicalAspects4D} and non-Abelian gauge theories~\cite{Dashen1971SomeFeaturesChiral, DiVecchia1980ChiralDynamicsLarge, Witten1980LargeNChiral, Gaiotto2017ThetaTimeReversal}.

More recently, it has been argued that QCD may be independent of $\theta$ and therefore conserve CP~\cite{Nakamura:2021meh, Ai2024CPConservationStrong}.
Although these claims are disputed~\cite{Benabou2025ClearingStrongCP,Bonanno:2026zzf}, they further motivate direct lattice verification of the $\theta$-dependence of $(3\!+\!1)$D non-Abelian gauge theories.
So far, sign-problem-free Lagrangian simulations of this $\theta$-dependence have relied on expansions around $\theta=0$ or on imaginary $\theta$ followed by analytic continuation~\cite{Vicari2009ThetaDependenceSU, Panagopoulos20114DSU3Gauge, DElia2012ThetaDependenceDeconfinement, Bonati2016ThetaDependenceSU3}.
This motivates sign-problem-free approaches to LGTs using the Hamiltonian formulation, shared by tensor network (TN) methods and quantum simulations.
TN algorithms have been applied to Abelian and non-Abelian LGTs in one~\cite{Banuls2017DensityInducedPhase, Banuls2018TensorNetworksLattice, Silvi2017FinitedensityPhaseDiagram, Silvi2019TensorNetworkSimulation, Rigobello2021EntanglementGeneration1+1D, Rigobello2023Hadrons1+1DHamiltonian} and two spatial dimensions~\cite{Kuramashi2019ThreedimensionalFiniteTemperature, Felser2020TwoDimensionalQuantumLinkLattice, Cataldi2024Simulating2+1DSU2, Cataldi2025RealTimeStringDynamics}, while their application in three spatial dimensions has so far focused on spin models~\cite{Garcia-Saez2013RenormalizationGroupContraction, Tepaske2021ThreedimensionalIsometricTensor} and Abelian LGTs~\cite{Magnifico2021LatticeQuantumElectrodynamics}, with a first study of a non-Abelian SU(2) LGT appearing only recently~\cite{Jha:2026luy}.
On the quantum simulation side, proof-of-concept implementations of Abelian and non-Abelian LGTs in (1+1)D and (2+1)D have been experimentally realized, and proposals for the simulation of (3+1)D LGTs on near-term hardware have been put forward (see, e.g.,  Refs.~\cite{DiMeglio2024QuantumComputingHighEnergy, Funcke2023ReviewQuantumComputing, Bauer2023QuantumSimulationHighEnergy, Bauer2023QuantumSimulationFundamental, Davoudi2026TowardQuantumComputing} for reviews).

Topological $\theta$-terms have been investigated in one spatial dimension using both TN methods (see, e.g., Refs.~\cite{Byrnes2002DensityMatrixRenormalization, Buyens2017FiniterepresentationApproximationLattice, Funcke2020TopologicalVacuumStructure,Dempsey:2025wia}) and quantum computing approaches (see, e.g., Refs.~\cite{Halimeh2022TuningTopologicalTheta, Zhang2025ObservationMicroscopicConfinement, Rouxinol2026SchwingerModelDynamical}), while Hamiltonian studies in higher dimensions are scarce.
Recently, Ref.~\cite {Kan2021Investigating3+1DTopological} derived a Hamiltonian formulation of the topological $\theta$-term for (3+1)D Abelian and non-Abelian LGTs. 
Using exact diagonalization, that work found evidence for a phase transition at fixed values of $\theta$ in the Abelian U(1) case~\cite{Kan2021Investigating3+1DTopological}.
So far, however, no Hamiltonian simulation of a (3+1)D \textit{non-Abelian} LGT with a $\theta$-term has been reported.

In this work, we fill this gap by numerically investigating the topological $\theta$-term in (3+1)D pure SU(2) Yang--Mills theory in the Hamiltonian formulation.
Using exact diagonalization on a single cube with periodic boundary conditions and minimal field truncation, we exploit the absence of a sign problem to determine the ground state and the low-energy spectrum as a function of the lattice gauge coupling $\coupling$ and the $\theta$-parameter.
We also use the entanglement entropy as a diagnostic of computational complexity for future TN and quantum-computing studies at larger lattice volumes.
Two papers appearing simultaneously with the present one revisit the formulation of Ref.~\cite{Kan2021Investigating3+1DTopological}, adding a term quadratic in $\theta$ that was omitted there~\cite{Rosanowski2026ContinuumLimitTheta}, and study (3+1)D SU(3) LGT with a $\theta$-term using neural quantum states~\cite{Lin2026SU3YangMillsTheta}.

\paragraph{Model.}
We consider a three-dimensional cubic lattice with $\Nsites$ vertices $\vecsite=(\site[x],\site[y],\site[z])$ and links $(\vecsite, \pm \latvec[k])$, where $\latvec[k]$ is a unit vector along $k\in\qty{x,y,z}$.
In the Kogut--Susskind (KS) formulation \cite{Kogut1975HamiltonianFormulationWilsons}, the (3+1)D pure SU(2) Hamiltonian without dynamical matter and with a topological $\theta$-term, derived from the transfer matrix  \cite{Kan2021Investigating3+1DTopological, Rosanowski2026ContinuumLimitTheta}, reads
\begin{align}
    \ham & =\frac{\coupling^{2}}{2\lspace}\!\sum_{\vecsite,i,\nu}\!\!\big(\eleE^{\nu}_{\vecsite,i}\big)^{2}
    +\frac{1}{\coupling^{2}\lspace}\!\sum_{\vecsite,j<k}\!\!
    \big[4{-}\big(\Apara^{\square}_{\vecsite,j,k}{+}\hc\big)\big],
    \label{eq_hamiltonian}\\
    &\text{where}\quad\eleE^{\nu}_{\vecsite,i}=\elmom^{\nu}_{\vecsite,i}+\ttheta\,\magn^{\nu}_{\vecsite,i}\quad \text{and}\quad \ttheta=\frac{\theta}{8\pi^{2}},
    \label{eq_electric_field}
\end{align}
with $i,j,k\in\qty{x,y,z}$, where $\coupling$ is the lattice gauge coupling, $\lspace$ the lattice spacing, $\theta$ the vacuum angle, and $\nu\in\qty{x,y,z}$ labels the generators $\pauli^{\nu}/2$ of the fundamental SU(2) representation.
The canonical field $\elmom^{\nu}_{\vecsite,i}\!\equiv\!\eleL^{\nu}_{\vecsite,\vecsite+\latvec[i]}$ is the generator of gauge transformations at $\vecsite$ on the link that leaves $\vecsite$ along $\latvec[i]$ [\cref{eq_gauss_law}], and $\sum_{\nu}(\elmom^{\nu}_{\vecsite,i})^{2}$ is the Casimir of this link.
The magnetic energy, whose minimum is set to zero by the constant $4=2\Tr\id$, contains the trace $\Apara^{\square}_{\vecsite,j,k}=\Tr\Apara_{\vecsite,j,k}$ of the parallel transporter around the plaquette with lower-left corner $\vecsite$ in the $(j,k)$ plane,
\begin{equation}
    \begin{split}
        &\Apara_{\vecsite,j,k}^{\square}
        =\Tr\Apara_{\vecsite,j,k}\\ &=\sum_{\substack{\alpha,\beta,\\\gamma,\eta}}\Apara_{\vecsite,{+}\latvec[j]}^{\alpha,\beta}
        \Apara_{\vecsite{+}\latvec[j],{+}\latvec[k]}^{\beta,\gamma}
        \Apara_{\vecsite{+}\latvec[j]{+}\latvec[k],{-}\latvec[j]}^{\gamma,\eta}
        \Apara_{\vecsite{+}\latvec[k],{-}\latvec[k]}^{\eta,\alpha}
    \end{split}
    \label{eq_plaquette}
\end{equation}
where $\alpha, \beta, \gamma, \eta$ are fundamental SU(2) indices in the irrep $(\spin\!=\!1/2, m\!=\!\pm1/2)$. 
The same transporter defines the magnetic field as
\begin{equation}
    \magn^{\nu}_{\vecsite,i}\!=\!-\iu\Tr\!\qty[\frac{\pauli^{\nu}}{2}\qty[\Apara_{\vecsite,j,k}-\Apara^{\dagger}_{\vecsite,j,k}]], \text{with } (i,j,k) \text{ cyclic},
    \label{eq_magnetic_field}
\end{equation}
a Hermitian operator on the plaquette orthogonal to $\latvec[i]$ with corner $\vecsite$ and paired with the link leaving $\vecsite$ along $\latvec[i]$~\cite{Rosanowski2026ContinuumLimitTheta}.
Since the plaquette of $\magn^{\nu}_{\vecsite,i}$ does not contain the link of $\elmom^{\nu}_{\vecsite,i}$, the two operators commute, and the square in \cref{eq_hamiltonian} gives the electric energy of the KS Hamiltonian $\ham_{\rm{KS}}$ and the two $\theta$-dependent terms. 
Namely, \mbox{$\ham\!=\!\ham_{\rm{KS}}+\ham_{\theta}$}, where
\begin{equation}
    \begin{split}
        \ham_{\theta}&\!=\!\frac{\coupling^{2}\ttheta}{\lspace}\sum_{\vecsite,i,\nu}\elmom^{\nu}_{\vecsite,i}\,\magn^{\nu}_{\vecsite,i}+\frac{\coupling^{2}\ttheta^{2}}{2\lspace}\sum_{\vecsite,i,\nu}\big(\magn^{\nu}_{\vecsite,i}\big)^{2},
    \end{split}
    \label{eq_topological_op}
\end{equation}
where $\sum_{i,\nu}\elmom^{\nu}_{\vecsite, i}\,\magn^{\nu}_{\vecsite, i}$ in the first term is a local operator that tends, up to normalization, to the CP-odd density $\vefield\cdot\vbfield$ in the naive continuum limit.
The second term, omitted in Ref.~\cite{Kan2021Investigating3+1DTopological}, completes the square~\cite{Rosanowski2026ContinuumLimitTheta, Hidalgo2026LatticeQuantumChromodynamics, Lin2026SU3YangMillsTheta}.

Because SU(2) is a continuous gauge group, each link Hilbert space is infinite-dimensional~\cite {Zohar2015FormulationLatticeGauge}.
Numerical and quantum simulations must therefore truncate it to a finite space.
This can be done through quantum-link models~\cite{Felser2020TwoDimensionalQuantumLinkLattice, Zohar2021QuantumSimulationLattice}, finite-subgroup constructions~\cite{Haase2021ResourceEfficientApproach}, digitized group manifolds~\cite{Hartung2022DigitisingSU2Gauge}, or fusion-algebra deformations~\cite{Zache2023QuantumClassicalSpinNetwork}.
Other formulations use magnetic or loop bases on the direct or dual lattice. 
These
can be efficient at weak coupling but require careful removal 
of the gauge redundancy~\cite{Kaplan2020GausssLawDuality, Bauer2023EfficientRepresentationSimulating, DAndrea2024NewBasisHamiltonian, Miranda-Riaza2026RenormalizedDualBasis, Raychowdhury2020LoopStringHadron, Mathur2023ExactDualityLocal, Grabowska2025FullyGaugefixedSU2, Fontana2025EfficientFiniteResourceFormulation}.
Here we instead impose an electric-energy cutoff in the SU(2) irrep basis~\cite{Zohar2015FormulationLatticeGauge, Cataldi2024Simulating2+1DSU2, Magnifico2025TensorNetworksLattice}, which preserves the standard Kogut--Susskind link labels and is natural in the strong-coupling regime.
In detail, we use the chromoelectric basis $\ket{\spin, \mL, \mR}$, where $\spin\!\in\!\mathbb{N}/2$ labels the color-spin irrep and $\mR,\mL\in\{-\spin,\ldots,+\spin\}$ label states within that irrep.
Any physical state $\ket{\physstate}$ satisfies SU(2) Gauss law at each site $\vecsite$, $\gaussop^{\nu}_{\vecsite}\ket{\physstate}=0$, imposed on the canonical generators (also at $\theta\neq0$), with
\begin{equation}
    \gaussop^{\nu}_{\vecsite}=\sum_{k=x,y,z}
    \qty[\eleR_{\vecsite-\latvec[k],\vecsite}^{\nu}+\eleL_{\vecsite,\vecsite+\!\latvec[k]}^{\nu}]\,,
    \;\;\forall \nu\in \{x,y,z\}\,,
    \label{eq_gauss_law}
\end{equation}
where $\eleR_{\vecsite-\latvec[k],\vecsite}^{\nu}$ and $\eleL_{\vecsite,\vecsite+\!\latvec[k]}^{\nu}$ generate gauge transformations on the link ends adjacent to $\vecsite$~\cite{Zohar2015FormulationLatticeGauge}.
In this basis, the canonical electric energy is diagonal and equals the link Casimir, $\momsq\ket{\spin,\mL,\mR}=\spin(\spin+1)\ket{\spin,\mL,\mR}$, while the parallel transporter changes $\spin$ by $\pm1/2$ through Clebsch--Gordan coefficients~\cite{SM}.
\begin{figure*}
    \includegraphics[width=1\textwidth]{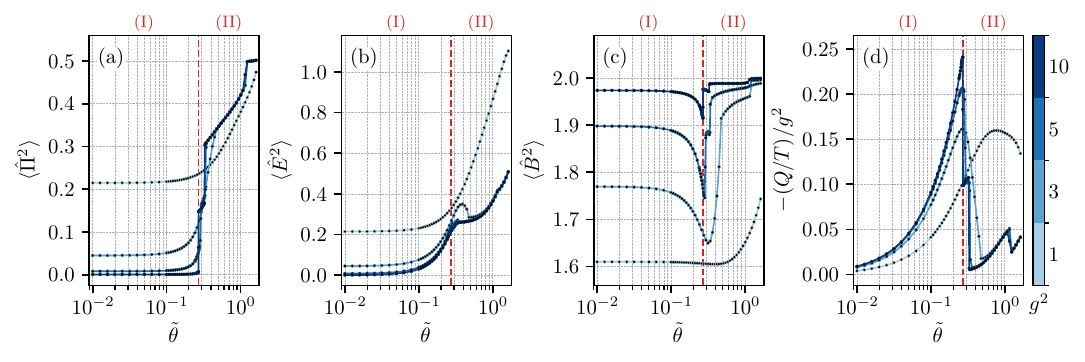}
    \caption{
    Ground-state observables of the SU(2) hardcore-gluon ($\jmax\!=\!1/2$) LGT on a $2\!\times\!2\!\times\!2$ lattice in PBC [\cref{eq_hamiltonian}] as functions of $\ttheta=\theta/8\pi^{2}$ for different gauge couplings $\coupling^{2}$ (color bar).
    (a)~Canonical electric energy $\avg{\momsq}$ per link, the link Casimir ($3/4$ for a $\spin\!=\!1/2$ link).
    (b)~Physical electric energy $\avg{\elensq}$ per link.
    (c)~Magnetic energy $\avg{\magsq}$ per plaquette ($2$ in the electric vacuum).
    (d)~Topological charge per unit time in \cref{eq_QT}, shown as $-(\topcharge/\Ttime)/\coupling^{2}$ in units of $1/\lspace$.
    The energies are defined in \cref{eq_observables}.
    Red dashed line: the first level crossing at strong coupling ($\coupling^{2}\!=\!10$), at $\tstar\!\simeq\!0.27$, between the regimes (I) and (II).
    }
    \label{fig_observables}
\end{figure*}
Using a dressed-site formulation for SU(2) \cite{Cataldi2024Simulating2+1DSU2, Calajo2024DigitalQuantumSimulation,  Cataldi2025RealTimeStringDynamics, Magnifico2025TensorNetworksLattice, Calajo2025QuantumManybodyScarring, Cataldi2026DisorderFreeLocalizationFragmentation} (see the Supplemental Material (SM)~\cite{SM}), we impose Gauss law in \cref{eq_gauss_law} at each site and obtain a qudit model whose local Hilbert space contains all gauge-invariant vertex configurations compatible with the maximal irrep $\jmax$ used to truncate the SU(2) gauge fields.
For the \emph{hardcore-gluon} truncation used here, $\jmax\!=\!1/2$, the local dimension is $\dloc\!=\!51$.
All numerical results use exact diagonalization on a $2\!\times\!2\!\times\!2$ lattice with periodic boundary conditions (PBC), implemented with the \href{https://github.com/gcataldi96/ed-lgt}{edlgt} library \cite{Cataldi2026EdlgtExactDiagonalization}.
We show results for the trivial flux-parity sector, which contains the electric vacuum~\cite{SM}, with $2\,034\,379$ gauge-invariant states; the odd sectors, which contain states with a single flux winding, have a slightly lower ground state only in narrow windows of $\ttheta$~\cite{SM}.

\paragraph{Local observables and topological charge.}
The effects of the topological $\theta$-term are visible in local ground-state observables $\avg{\obs}\!\equiv\!\mel{\psigs}{\obs}{\psigs}$.
We focus on the canonical and the physical electric energy and the magnetic energy, for $\ttheta\in[0.01,1.6]$:
\begin{equation}
    \begin{aligned}
        \avg{\momsq}&\!=\!\frac{1}{\Nplaqs}\!\sum_{\vecsite,i,\nu}\avg{\big(\elmom^{\nu}_{\vecsite,i}\big)^{2}},\;
        \avg{\elensq}\!=\!\frac{1}{\Nplaqs}\!\sum_{\vecsite,i,\nu}\!\avg{\big(\eleE^{\nu}_{\vecsite,i}\big)^{2}},  \\
        \avg{\magsq}  & =\frac{1}{2\Nplaqs}\sum_{\vecsite,j<k}\avg{4-\Apara^{\square}_{\vecsite,j,k}-\hc},
    \end{aligned}
    \label{eq_observables}
\end{equation}
with $\Nplaqs=24$ the number of plaquettes, equal to that of links.
In addition, we measure the topological charge per unit time through the ground-state energy $\Egs$,
\begin{equation}
    \frac{\topcharge}{\Ttime}\equiv-\pdv{\Egs}{\theta}=-\frac{\Nplaqs}{8\pi^{2}}\pdv{\Eplaq}{\ttheta},
    \label{eq_QT}
\end{equation}
with $\Eplaq\!=\!\Egs/\Nplaqs$ the ground-state energy density.
Using the Hellmann--Feynman theorem, $\topcharge/\Ttime\!=\!-(\coupling^{2}/8\pi^{2}\lspace)\sum_{\vecsite,i,\nu}\avg{\eleE^{\nu}_{\vecsite,i}\magn^{\nu}_{\vecsite,i}}$ contains both $\theta$-dependent terms of \cref{eq_topological_op}.

\begin{figure}
    \includegraphics[width=1\columnwidth]{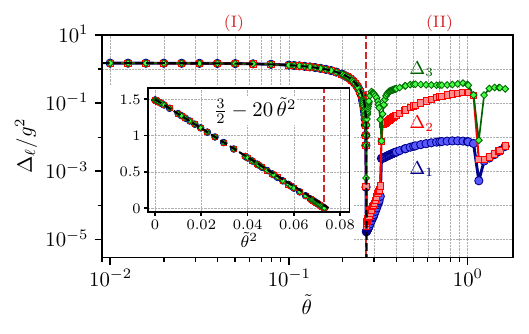}
    \caption{%
        The three lowest gaps $\Delta_{\ell}=E_{\ell}-\Egs$ ($\ell=1,2,3$) of the zero-momentum sector at $\coupling^{2}\!=\!10$, in units of $\coupling^{2}$, on logarithmic axes.
        Black dashed line: the leading-order strong-coupling estimate $\Delta_{1}/\coupling^{2}\!=\!3/2-20\ttheta^{2}$ for the six-fold flux-line level, three of whose states have zero momentum; it closes at the first level crossing $\tstar\simeq0.27$ (red dashed line), between the regimes (I) and (II).
        Inset: the same gaps against $\ttheta^{2}$, on linear axes.}
    \label{fig_levels}
\end{figure}

As shown in \cref{fig_observables}, at strong coupling ($\coupling^{2}=10$), all these observables reveal two regimes in $\ttheta$, separated by a level crossing at $\tstar\simeq0.27$, the value at which the lowest gap $\Delta_{1}$ of the zero-momentum sector closes (\cref{fig_levels}).
(I)~For $\ttheta<\tstar$, the ground state is the electric vacuum, with $\avg{\momsq}\approx0$, $\avg{\magsq}\approx2$, and $\avg{\elensq}\approx3\ttheta^{2}$ from the $\ttheta^{2}$ term alone.
Indeed, the linear $\theta$-term does not act on the electric vacuum, and $\topcharge/\Ttime=-(9/\pi^{2})\,\coupling^{2}\ttheta/\lspace$ comes from the $\ttheta^{2}$ term alone (see \cref{fig_observables}(d)).
Around $\ttheta \simeq \tstar$, a level crossing replaces the electric vacuum with states of two parallel winding flux lines: $\avg{\momsq}$ jumps from $0.01$ to $0.15$, and $\avg{\magsq}$, which dips before the crossing, returns close to $2$, while $\avg{\elensq}$, which dominates the energy, only changes slope.
Correspondingly, the topological charge displays a significant drop
in magnitude. 
(II)~Beyond the first level crossing, $\ttheta > \tstar$, the linear term in $\ttheta$ compensates up to $90\%$ of the $\ttheta^{2}$ part.
The ground state changes again at $\ttheta\approx0.33$ and near $1.2$, each time to states with more excited links, up to $\avg{\momsq}\approx1/2$ (corresponding to 16/24 active links in the $\spin=1/2$ irrep).
As the gauge coupling $\coupling$ decreases, the vacuum regime ends in a smooth rearrangement, and at $\coupling^{2}=1$ no level crossing occurs up to $\ttheta=1.6$.
For compact U(1), the same two regimes appear at strong coupling, with $\tstar\simeq0.39$~\cite{SM}.

Even on this small system, the low-energy spectrum shows how the ground state changes.
As shown in \cref{fig_levels} for $\coupling^{2}\!=\!10$, the first three gaps $\Delta_{\ell}\!=\!E_{\ell}\!-\!\Egs$ between excited states $E_{\ell}$ ($\ell\in\qty{1,2,3}$) and the ground state $\Egs$ of the zero-momentum sector shrink together towards $\tstar$.
At strong coupling, the lowest excitations above the vacuum are pairs of diagonally opposite flux lines winding around the periodic lattice, which form a six-fold degenerate level; at leading order, their gap is $\Delta_{1}/\coupling^{2}\simeq3/2-20\ttheta^{2}$ (black dashed line in \cref{fig_levels}).
This gap has three contributions: the electric energy $3\coupling^{2}/2$ of the four $\spin\!=\!1/2$ links; a $\ttheta^{2}$ energy only half that of the vacuum ($18\coupling^{2}\ttheta^{2}$ against $36\coupling^{2}\ttheta^{2}$); and the linear $\theta$-term, which acts on the flux lines but not on the vacuum and lowers their energy by a further $2\coupling^{2}\ttheta^{2}$ at second order.
The gap therefore closes at $\tstar\!\simeq\!0.27$.
The reduced $\ttheta^{2}$ energy of the flux lines is a truncation effect: at $\jmax\!=\!1/2$, the magnetic field cannot raise their excited links to $\spin=1$.
For larger $\jmax$, this reduction only affects flux lines at the cutoff, which at this order cross the vacuum only at $\ttheta\simeq0.43$ ($\jmax\!=\!1$) and $0.55$ ($\jmax\!=\!3/2$) (see SM \cite{SM}).

The three gaps closing together at $\tstar\simeq0.27$ correspond to the three zero-momentum states of the six-fold flux-line level (the other three have momenta $(\pi,\pi,0)$, $(\pi,0,\pi)$, $(0,\pi,\pi)$).
At $\tstar$, the gaps $\Delta_{1}$ and $\Delta_{2}$ drop to $10^{-5}$--$10^{-4}\coupling^{2}$, until they jump to about $2\times10^{-3}\coupling^{2}$ and $2\times10^{-2}\coupling^{2}$ at $\ttheta\approx0.33$; $\Delta_{1}$ then stays below $10^{-2}\coupling^{2}$ up to $\ttheta=1.6$. For $\ttheta\gtrsim1.2$, $\Delta_{2}$ falls below $10^{-2}\coupling^{2}$ as well, and the ground state becomes nearly degenerate; as every excited link is at the cutoff, this degeneracy may depend on the gauge-field truncation.
The ground state has zero momentum at every computed point.
Whether any of these crossings survives without truncation and turns into a phase transition in the thermodynamic limit must be tested at larger truncations and volumes~\cite{Sachdev1999QuantumPhaseTransitions}.

\begin{figure}
    \includegraphics[width=1\columnwidth]{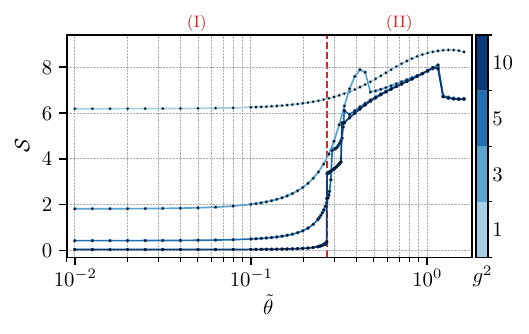}
    \caption{%
        Von Neumann entanglement entropy $\entropy$ of two neighboring sites in the ground state as a function of $\ttheta$ for different values of the gauge coupling $\coupling^{2}$ (color bar). Red dashed line: the first level crossing $\tstar\simeq0.27$ at $\coupling^{2}=10$.
    }
    \label{fig_entropy}
\end{figure}

\paragraph{Entanglement entropy.}
As a further diagnostic, we compute the von Neumann entanglement entropy $\entropy=-\Tr[\density_{A}\log_{2}\density_{A}]$ (in bits) of the reduced density matrix $\density_{A}$ of two neighboring sites (\cref{fig_entropy}).
At $\coupling^{2}\!=\!10$, $\entropy\!<\!0.4$ in the vacuum regime; it jumps to $3.4$ at $\tstar$ and to $5.6$ at $\ttheta\!\approx\!0.33$, and then rises to $8.0$ at $\ttheta\!\approx\!1.1$.
At $\coupling^{2}\!=\!1$, it grows from $6.2$ at $\ttheta\!=\!0$ to $8.7$ at $\ttheta\!\approx\!1.3$.
Beyond $\tstar$, the entanglement at strong coupling is comparable to that at $\coupling^{2}=1$, and to that of LGTs at weak coupling without a topological term~\cite{Cataldi2024Simulating2+1DSU2, Magnifico2025TensorNetworksLattice}.
This suggests the use of optimized local bases, in which magnetic fluctuations are more local~\cite{Majcen2025OptimalLocalBasis, Fontana2025EfficientFiniteResourceFormulation}.
Where the lowest levels are nearly degenerate, $\entropy$ changes abruptly wherever their order changes.


\paragraph{Quantum computing and TN prospects.}
Digital quantum simulations and TN methods may eventually access larger lattice volumes.
At $\jmax=1/2$, the dressed-site dimension $\dloc=51$ requires six qubits per vertex, \idest\ 48 qubits for the cube considered here, a number within reach of existing devices.
The main obstacles are circuit depth and connectivity: each vertex is coupled to six neighbors through multi-body terms, which give deep, highly connected circuits for quantum imaginary-time evolution and Krylov methods~\cite{Motta2020DeterminingEigenstatesThermal, Yoshioka2025KrylovDiagonalizationLarge}, while variational algorithms~\cite{Peruzzo2014VariationalEigenvalueSolver} face rapidly growing parameter spaces and barren plateaus~\cite{McClean2018BarrenPlateausQuantum}.
The (3+1)D $\theta$-term in non-Abelian LGTs therefore remains a long-term target for quantum hardware.

In the near term, TN methods are more promising: they have simulated (3+1)D Abelian LGTs on $8^{3}$ lattices for static properties~\cite{Magnifico2021LatticeQuantumElectrodynamics} and on $4^{3}$ lattices for real-time dynamics~\cite{Zwolfer2026RealTimeStringDynamics}, with an efficiency that depends on the entanglement~\cite{Magnifico2025TensorNetworksLattice}.
According to \cref{fig_entropy}, the vacuum regime at strong coupling, with $\entropy<0.4$ bits between neighboring sites, should be easily accessible, while beyond $\tstar$ the entropy reaches about $8$ bits, as at weak coupling, and larger bond dimensions will be needed.
Since $\tstar$ depends on the truncation, controlled studies will also need larger truncations, which enlarge the dressed site from $\dloc=51$ to $977$ states for SU(2) and from $141$ to $1751$ for U(1)~\cite{Magnifico2025TensorNetworksLattice}.

\paragraph{Conclusions.}
In this work, we present the first numerical study of the topological $\theta$-term in a (3+1)D pure SU(2) LGT in the Hamiltonian formulation.
Using exact diagonalization on a single periodic cube and minimal field truncation, we determined the ground state and the low-energy spectrum as functions of $\coupling$ and $\theta$.
At strong coupling, a first level crossing at $\tstar\simeq0.27$ replaces the electric vacuum by a multiplet of winding flux loops, and the ground state changes again at $\ttheta\approx0.33$ and $1.2$, with nearly degenerate lowest levels. These crossings appear as jumps in the topological charge per unit time.
As expected at finite lattice spacing, our results are not $2\pi$-periodic in $\theta$. Similar distortions of $2\pi$-periodicity have been observed numerically in (1+1)D Abelian LGTs, where the transition at $\theta=\pi$ and the $2\pi$-periodicity are recovered in the continuum limit~\cite{Gattringer2015DualSimulationTwodimensional}.
In particular, we find no feature at $\theta=\pi$, \idest\ $\ttheta=1/(8\pi)\simeq0.04$, whereas the first level crossing occurs at $\theta^{*}\simeq21$.
We attribute this crossing to the finite lattice spacing and the field truncation~\cite{SM}, rather than to a remnant of the expected transition at $\theta=\pi$.
We expect that larger volumes, higher truncations, and the approach to the continuum limit restore the periodicity and lead to a single transition at $\theta=\pi$ in (3+1)D SU(2)~\cite{Gaiotto2017ThetaTimeReversal}.

Our results can also be compared with other studies of the $\theta$-dependence of Yang--Mills theory. 
For $\ttheta<\tstar$, we find that the lowest excitations at strong coupling are winding flux loops, whose energy decreases quadratically with $\theta$.
This agrees qualitatively with Monte Carlo simulations of SU(3) at imaginary $\theta$ extrapolated to the continuum, in which both the string tension and the mass gap are found to decrease quadratically with real $\theta$~\cite{Bonanno:2024ggk}, and with a glueball model with fractional anomalous determinants that gives negative $\mathcal{O}(\theta^{2})$ corrections to the mass gap~\cite{Giacosa2026GlueballsFractionalAnomalous}. Moreover, at small $\theta$, the ground-state energy behaves as $\theta^{2}(1+\btwo\theta^{2})$ with $\btwo<0$ at all couplings considered~\cite{SM}, as in Monte Carlo simulations at imaginary $\theta$~\cite{Bonati2016ThetaDependenceSU3, Bonanno:2020hht} and in the glueball model~\cite{Giacosa2026GlueballsFractionalAnomalous}.
These effects depend on the truncation, and on a single cube at strong coupling, they are not expected to agree quantitatively with the continuum results.

Below $\tstar$ and within the volume and truncation accessible here, we thus find no sign of the screening of color fields and loss of confinement at $\theta\neq0$ proposed in Ref.~\cite{Nakamura:2021meh}: the ground state remains the electric vacuum, and winding flux loops cost a finite energy that varies smoothly with $\theta$.
Since that proposal concerns long-distance effects, a conclusive test requires larger volumes, which the tensor-network methods discussed above may reach.
Our results do not address the argument of Ref.~\cite{Ai2024CPConservationStrong}, which concerns the order of the infinite-volume limit and the sum over topological sectors.

Reaching larger volumes and higher truncations requires methods beyond exact diagonalization, each with complementary strengths.
Neural quantum states, applied to (3+1)D SU(3) with a $\theta$-term in a simultaneous work~\cite{Lin2026SU3YangMillsTheta}, are not restricted by a field truncation, and networks trained on smaller lattices can be transferred efficiently to larger ones, while tensor networks offer accuracy that can be systematically improved through the bond dimension.
To assess the latter, we provided the first entanglement-entropy analysis of a (3+1)D SU(2) LGT with a $\theta$-term: the entropy is small in the vacuum regime at strong coupling but grows to values comparable to those at weak coupling beyond $\tstar$, so that larger bond dimensions will be needed there~\cite{Magnifico2021LatticeQuantumElectrodynamics}.
Quantum algorithms remain a longer-term direction.
The exact results on the minimal cube studied here, free of variational and sampling errors, can serve as a benchmark for all of these approaches.

\paragraph{Acknowledgments.}
We thank Simran Singh, Nico Dichter, Simone Montangero, Karl Jansen, Carsten Urbach, Claudio Bonanno, Joshua Lin, Jane Kim, Misha Shifman, and Gia Dvali for insightful discussions. 
The research leading to these results has received funding from the following organizations: the Max Planck Society;
the Deutsche Forschungsgemeinschaft (DFG, German Research Foundation) under Germany's Excellence Strategy --- the Clusters of Excellence ``Munich Center for Quantum Science and Technology'' (MCQST) EXC-2111 -- 390814868, ``Color meets Flavor'' (CmF) EXC 3107 -- 533766364, and ``Matter and Light for Quantum Computing'' (ML4Q) EXC 2004/2 -- 390534769, and as part of the CRC 1639 NuMeriQS -- project no.\ 511713970;
the European Union via NextGenerationEU Project no.\ CN00000013-Italian Research Center on HPC, Big Data and Quantum Computing (ICSC), via the Quantum Technology Flagship project PASQuanS2.1;
the Italian Ministry of University and Research (MUR) via the Departments of Excellence 2023-2027 project Quantum Frontiers;
the World Class Research Infrastructure -- Quantum Computing and Simulation Center (QCSC) of Padova University;
the Italian Istituto Nazionale di Fisica Nucleare (INFN) via Iniziativa Specifica project IS-Quantum;
Regione Veneto via program PR Veneto FESR 2021-2027 project CONVECS.
This work is part of the Quantum Computing for High-Energy Physics (QC4HEP) working group. 
The authors gratefully acknowledge the granted access to the Marvin cluster hosted by the University of Bonn. In this work, Claude Opus 5.5 by Anthropic was used to polish and reformulate text drafted by the authors, and to assist with code development. All output was reviewed and verified by the authors, who take full responsibility for the content of this work.
\bibliography{bibliography}
\clearpage
\onecolumngrid
\begin{center}
    \textbf{\large Supplemental Material for ``Simulating (3+1)D SU(2) Hamiltonian lattice gauge theory with a topological $\theta$-term''}\\[5pt]
    \vspace{0.1cm}
    \begin{quote}
        {\small This Supplemental Material details the model derivation and the numerical methods, gives the small-$\theta$ expansion of the ground-state energy, and compares the SU(2) results with those of the compact U(1) theory. }\\[10pt]
    \end{quote}
\end{center}
\setcounter{equation}{0}
\setcounter{figure}{0}
\setcounter{table}{0}
\setcounter{page}{1}
\setcounter{section}{1}
\makeatletter
\renewcommand{\theequation}{S\arabic{equation}}
\renewcommand{\thefigure}{S\arabic{figure}}
\renewcommand{\thesection}{S\Roman{section}}
\renewcommand{\thepage}{\arabic{page}}
\renewcommand{\thetable}{S\arabic{table}}
\vspace{0cm}
\twocolumngrid
\normalsize
\section{Dressed-site formulation of the SU(2) Hamiltonian with topological term}
\begin{figure}
    \includegraphics[width=0.7\columnwidth]{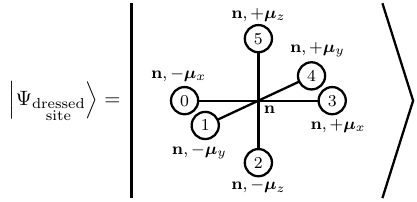}
    \caption{\textbf{3D Dressed-site internal structure.}
        One possible internal ordering of the half-link (rishon) degrees of freedom forming the SU(2) singlets at site $\vecsite$.
        Each dressed-site operator is written as a tensor product of internal degrees of freedom sorted in this order (see, for instance, \cref{eq_SU2_corner_operators,eq_SU2_xoperator}).}
    \label{fig_dressedsite}
\end{figure}

We outline the dressed-site implementation of the (3+1)D pure SU(2) Kogut--Susskind Hamiltonian in \cref{eq_hamiltonian}, extending the formulation of Ref.~\cite{Cataldi2024Simulating2+1DSU2} to include the two $\theta$-dependent terms of \cref{eq_topological_op}.
The construction has three steps \cite{Magnifico2025TensorNetworksLattice}: (i) decompose the SU(2) gauge field into rishon modes and rewrite gauge operators on the two half-links; (ii) build the local dressed basis from SU(2)-singlet combinations of those half-links; (iii) rewrite the Hamiltonian in terms of dressed-site operators.
In the chromoelectric basis $\ket{\spin,\mL,\mR}$ of the main text, the generators of gauge transformations on the two ends of a link act as
\begin{equation}
    \label{eq_LR_rishon_rotations}
    \begin{split}
        \mel{\spin^{\prime} \mL^{\prime} \mR^{\prime}}{\eleL^{\nu}}{ \spin \mL \mR } & =\delta_{\spin,\spin^{\prime}}\spinmat^{(\spin)\nu}_{\mL^{\prime},\mL} \delta_{\mR^{\prime},\mR}\,, \\
        \mel{\spin^{\prime} \mL^{\prime} \mR^{\prime} }{\eleR^{\nu}}{\spin \mL \mR } & =\delta_{\spin,\spin^{\prime}}\delta_{\mL^{\prime},\mL} \spinmat^{(\spin)\nu}_{\mR^{\prime},\mR}\,,
    \end{split}
\end{equation}
where $\spinmat^{(\spin)\nu}$ are the spin-$\spin$ $\mathfrak{su}(2)$ matrices and $\delta$ is the Kronecker delta~\cite{Zohar2015FormulationLatticeGauge}.
The canonical electric energy is diagonal and coincides with the link Casimir operator $\momsq\!=\!\sum_{\nu}(\eleR^{\nu})^2\!=\!\sum_{\nu}(\eleL^{\nu})^2$, with $\momsq\ket{\spin,\mL,\mR}=\spin(\spin+1)\ket{\spin,\mL,\mR}$, and the parallel transporter $\NApara$ acts through Clebsch--Gordan coefficients $\cg$ as
\begin{equation}
    \label{eq_parallel_transporter}
    \begin{aligned}
        \mel{\spin^{\prime}\mL^{\prime}\mR^{\prime}}{\Apara^{\alpha\beta}}{\spin\mL \mR}\;
         & {=}\;\overline{\cg^{\spin,\mL}_{\jonehalf,\alpha;\spin^{\prime},\mL^{\prime}}}
        \cg^{\spin^{\prime},\mR^{\prime}}_{\spin,\mR;\jonehalf,\beta}.
    \end{aligned}
\end{equation}
We represent each link through two bosonic rishon modes acting on the left ($L$) and right ($R$) SU(2) link representations $\ket{\spin, \mL}$ and $\ket{\spin, \mR}$.
The rishon modes transform under the generators
\begin{equation}
    \tgenerator^{\nu}
    \!\!=\!\bigoplus_{\spin=0}^{\jmax}
    \spinop^{(\spin)\nu}\!\!=\!
    \diag\qty(\spinop^{(0)\nu},\spinop^{(1{/}2)\nu},\dots \spinop^{(\jmax)\nu}),
    \label{eq_Tgenerator}
\end{equation}
where $\spinop^{(\spin)\nu}$ are the $\nu\!\in\!\qty{x,y,z}$ spin operators in the $\spin$ irrep.
Because left and right SU(2) irreps are equivalent, the link Casimir can be computed on either half-link: $\momsq\!=\!\momsq_{L}\!=\!\momsq_{R}\!=\!(\momsq_{L}\!+\!\momsq_{R})/2$, with
\begin{equation}
    \momsq_{L(R)}\!\!=\!\!\sum_{\nu}(\tgenerator^{\nu})^{2}\!=\!\bigoplus_{\spin=0}^{\jmax}(\spin(\spin+1))\sum_{\mLR}\!\ketbra{\spin, \mLR\!}{\spin, \mLR\!},
\end{equation}
where, on a link ($\vecsite, \latvec$), the left and right ends are denoted by $\vecsite,\!+\latvec$ and $\vecsite\!\!+\!\!\latvec,\!-\!\latvec$, respectively.
The parallel transporter is then a bilinear in rishon operators \cite{Cataldi2024Simulating2+1DSU2}:
\begin{equation}
    \NApara_{\vecsite,+\latvec}{=}
    \sum_{\gamma}\qty[\iu\pauli^{y}_{\alpha\gamma} \rishon_{\vecsite,+\!\latvec}^{\gamma\dagger}{\otimes}\rishon_{\vecsite+\latvec,-\latvec}^{\beta\dagger}
        {+}\iu\pauli^{y}_{\beta\gamma} \rishon_{\vecsite,+\latvec}^{\alpha}{\otimes} \rishon_{\vecsite+\latvec,-\latvec}^{\gamma}].
    \label{eq_rishon_bilinear}
\end{equation}
For a truncation $\jmax$ of the SU(2) irrep, the bosonic rishon operators are \cite{Cataldi2024Simulating2+1DSU2}
\begin{equation}
    \rishon^{\gla(\rla)}{=}\!\sum_{\spin=0}^{\jmax-\frac{1}{2}}\sum_{m=-\spin}^{\spin}\!\!\rishcoef(\spin,m,\gla(\rla)) \ket{\spin,m}\bra{\spin{+}\mbox{$\frac{1}{2}$},m{\cmp}\mbox{$\frac{1}{2}$}}
    \label{eq_SU2_general_rishon}
\end{equation}
where the function $\rishcoef(\spin,m,\alpha)$ reads
\begin{equation}
    \rishcoef\qty(\spin,m,\gla(\rla))=\sqrt{\frac{\spin\cmp m+1}{\sqrt{(2\spin+1)(2\spin+2)}}}.
\end{equation}
In the minimal, or hardcore-gluon, truncation $\jmax=1/2$ \cite{Cataldi2024Simulating2+1DSU2, Calajo2024DigitalQuantumSimulation, Calajo2025QuantumManybodyScarring, Cataldi2026DisorderFreeLocalizationFragmentation, Cataldi2025RealTimeStringDynamics}, the parallel transporter simplifies to
\begin{equation}
    \Apara_{\vecsite,+\!\latvec[k]}^{\alpha,\beta}
    =\rishon_{\vecsite,+\!\latvec[k]}^{\alpha}
    \otimes\rishon^{\beta,\dagger}_{\vecsite+\!\latvec[k],-\latvec[k]},
    \label{eq_hg_rishon}
\end{equation}
where the rishon modes read\footnote{The matrices in \cref{eq_rishon_definition} are not the operators $\rishon^{\alpha}$ of \cref{eq_SU2_general_rishon} but the sums $\rishon^{\alpha}+\sum_{\gamma}\iu\pauli^{y}_{\alpha\gamma}\rishon^{\gamma\dagger}$, with $\rla$ ($\gla$) for $\alpha=+1/2$ ($-1/2$); between states with the same irrep on both halves of a link, \cref{eq_hg_rishon} then has the same matrix elements as \cref{eq_rishon_bilinear}.}
\begin{align}
    \rishon_{\rla}
                        & = \frac{1}{\sqrt[4]{2}} \qty(
    \begin{array}{c|cc}
            0 & 1 & 0 \\
            \hline
            0 & 0 & 0 \\
            1 & 0 & 0 \\
        \end{array}) &
    \rishon_{\gla}      & = \frac{1}{\sqrt[4]{2}} \qty(
    \begin{array}{c|cc}
            0  & 0 & 1 \\
            \hline
            -1 & 0 & 0 \\
            0  & 0 & 0 \\
        \end{array}).
    \label{eq_rishon_definition}
\end{align}
At any truncation, this decomposition lets us treat the two half-link degrees of freedom independently, while constraining them to carry the same irrep.
We can then (1) group the rishon modes attached to each lattice site, (2) order them as in \cref{fig_dressedsite}, and (3) build a dressed-site basis restricted to gauge-invariant rishon combinations \cite{Magnifico2021LatticeQuantumElectrodynamics, Cataldi2025HamiltonianLatticeGauge}.
Each Hamiltonian term in \cref{eq_hamiltonian}, with the square expanded as in \cref{eq_topological_op}, is then rewritten in this dressed-site basis.
For example, using the parallel-transporter decomposition, the magnetic plaquette in \cref{eq_plaquette} becomes a sum of four-body dressed-site terms.
Within the hardcore-gluon truncation in \cref{eq_hg_rishon}, the magnetic plaquette operator $\Apara^{\square}_{\vecsite,j,k}$ reads, with $\Apara_{\vecsite+\latvec[k],-\latvec[k]}\!\equiv\!\Apara^{\dagger}_{\vecsite,+\latvec[k]}$ for a link traversed backwards,
\begin{equation}
    \begin{split}
          & \Apara_{\vecsite,j,k}^{\square}=\Tr\Apara_{\vecsite,j,k}=\!\!\!\sum_{\alpha,\beta,\gamma,\eta}
        \Apara_{\vecsite,j,k}^{\alpha,\beta,\gamma,\eta}                                                   \\
        = & \!\!\!\sum_{\alpha,\beta,\gamma,\eta}
        \qty[\Apara_{\vecsite,+\!\latvec[j]}^{\alpha,\beta}
            \Apara_{\vecsite+\!\latvec[j],+\!\latvec[k]}^{\beta,\gamma}
            \Apara_{\vecsite+\!\latvec[j]+\!\latvec[k],-\latvec[j]}^{\gamma,\eta}
        \Apara_{\vecsite+\!\latvec[k],-\latvec[k]}^{\eta,\alpha}]                                          \\
        = & \!\!\!\sum_{\alpha,\beta,\gamma,\eta}\!\!\Big[\qty(\rishon_{\vecsite,+\!\latvec[j]}^{\alpha}
            \rishon^{\beta,\dagger}_{\vecsite+\!\latvec[j],-\latvec[j]})
            \qty(\rishon_{\vecsite+\!\latvec[j],+\!\latvec[k]}^{\beta}
        \rishon^{\gamma,\dagger}_{\vecsite+\!\latvec[j]+\!\latvec[k],-\latvec[k]})\times                   \\
          & \quad\qty(\rishon^{\gamma}_{\vecsite+\!\latvec[j]+\!\latvec[k],-\latvec[j]}
            \rishon_{\vecsite+\!\latvec[k],+\latvec[j]}^{\eta,\dagger})
            \qty(\rishon^{\eta}_{\vecsite+\!\latvec[k],-\latvec[k]}
        \rishon_{\vecsite,+\!\latvec[k]}^{\alpha,\dagger})\Big]                                            \\
        = & \!\!\!\sum_{\alpha,\beta,\gamma,\eta}\Big[\qty(\rishon_{\vecsite,+\!\latvec[j]}^{\alpha}
            \rishon_{\vecsite,+\!\latvec[k]}^{\alpha,\dagger})
            \qty(\rishon_{\vecsite+\!\latvec[j],+\!\latvec[k]}^{\beta}
        \rishon^{\beta,\dagger}_{\vecsite+\!\latvec[j],-\latvec[j]})\times                                 \\
    & \qty(\rishon^{\gamma}_{\vecsite+\!\latvec[j]+\!\latvec[k],-\latvec[j]}
    \rishon^{\gamma,\dagger}_{\vecsite+\!\latvec[j]+\!\latvec[k],-\latvec[k]})
    \qty(\rishon^{\eta}_{\vecsite+\!\latvec[k],-\latvec[k]}
    \rishon_{\vecsite+\!\latvec[k],+\latvec[j]}^{\eta,\dagger})\Big].
    \end{split}
    \label{eq_plaquette_hg1}
\end{equation}
Finally, introducing the dressed-site \emph{corner} operator in the ($\latvec[1],\latvec[2]$)-plane as:
\begin{equation}
    \corner_{\vecsite,\latvec[1],\latvec[2]}=
    \sum_{\alpha}
    \rishon^{\alpha}_{\vecsite,\latvec[1]}\rishon^{\alpha,\dagger}_{\vecsite,\latvec[2]},
    \label{eq_corner_hg}
\end{equation}
we express the plaquette operator in the standard Kogut--Susskind magnetic term (even at $\theta=0$) as follows:
\begin{equation}
    \begin{split}
        \Apara_{\vecsite,j,k}^{\square}= & \Big[\corner_{\vecsite, +\latvec[j],+\!\latvec[k]}\corner_{\vecsite+\!\latvec[j], +\!\latvec[k],-\latvec[j]}\times\\
    & \quad \times \corner_{\vecsite+\!\latvec[j]+\!\latvec[k], -\latvec[j],-\latvec[k]}\corner_{\vecsite+\!\latvec[k],-\latvec[k],+\latvec[j]}\Big].
    \end{split}
    \label{eq_plaquette_hg2}
\end{equation}
Using the internal order in \cref{fig_dressedsite}, a corner operator such as $\corner_{\vecsite,-\!\latvec[y],+\latvec[x]}$ reads
\begin{equation}
    \begin{split}
          & \corner_{\vecsite,-\!\latvec[y],+\latvec[x]}\!=\!\sum_{\alpha}\rishon^{\alpha}_{\vecsite,-\!\latvec[y]}\rishon^{\alpha,\dagger}_{\vecsite,+\!\latvec[x]} \\
        = & \!\!\sum_{\alpha}\id_{\vecsite,-\!\latvec[x]}\!\!\otimes\!
        \rishon^{\alpha}_{\vecsite,-\!\latvec[y]}\!\otimes\!
        \id_{\vecsite,-\!\latvec[z]}\!\!\otimes\!
        \rishon^{\alpha,\dagger}_{\vecsite,+\!\latvec[x]}\otimes
        \id_{\vecsite,+\!\latvec[y]}\!\otimes\!
        \id_{\vecsite,+\!\latvec[z]}
        \raisetag{+2.5\baselineskip}
    \end{split}
    \label{eq_SU2_corner_operators}
\end{equation}
where $\id$ is the identity operator.
For the two terms of \cref{eq_topological_op}, we introduce the $\pauli$-dressed corner operators $\Ycorner^{\nu}_{\vecsite,+\latvec[j],+\latvec[k]}$ and $\Xcorner^{\latvec[i]}_{\vecsite,+\latvec[j],+\latvec[k]}$,
\begin{subequations}
    \begin{align}
        \Ycorner^{\nu}_{\vecsite,+\latvec[j],+\latvec[k]}& =\sum_{\alpha,\beta}
        \frac{\pauli^{\nu}_{\alpha,\beta}}{2}
        \rishon^{\beta}_{\vecsite,+\latvec[j]}
        \rishon^{\alpha,\dagger}_{\vecsite,+\latvec[k]},
        \label{eq_Yoperator}                                                                \\
        \Xcorner_{\vecsite,+\!\latvec[j],+\!\latvec[k]}^{\latvec[i]} & =-\iu\sum_{\nu}
        \tgenerator^{\nu}_{\vecsite,+\!\latvec[i]}\,\Ycorner^{\nu}_{\vecsite,+\latvec[j],+\latvec[k]}.
        \label{eq_Xoperator}
    \end{align}
\end{subequations}
The operator $\Xcorner$ absorbs the electric field of the link that leaves $\vecsite$ along $\latvec[i]$, $\elmom^{\nu}_{\vecsite,i}\!=\!\tgenerator^{\nu}_{\vecsite,+\latvec[i]}$, \idest\ the rishon generator of \cref{eq_Tgenerator} on the half-link $(\vecsite,+\latvec[i])$.
Both $\tgenerator^{\nu}$ and $\Ycorner^{\nu}$ transform in the adjoint representation of the gauge group at $\vecsite$, and the sum over $\nu$ contracts them into a gauge-invariant operator.
Then, the linear topological operator in \cref{eq_topological_op}, $\topq_{\vecsite}=\sum_{i,\nu}\elmom^{\nu}_{\vecsite,i}\,\magn^{\nu}_{\vecsite,i}$, can be written as the sum of four-body dressed-site corner terms:
\begin{equation}
    \begin{split}
        \topq & _{\vecsite}=
        \sum_{(i,j,k)\text{ cyclic}}
        \Big[\Xcorner_{\vecsite,+\!\latvec[j],+\!\latvec[k]}^{\latvec[i]}
        \corner_{\vecsite+\!\latvec[j], +\!\latvec[k],-\latvec[j]}\times                          \\
              & \quad\times \corner_{\vecsite+\!\latvec[j]+\!\latvec[k], -\latvec[j],-\latvec[k]}
            \corner_{\vecsite+\!\latvec[k],-\latvec[k],+\latvec[j]}+\hc\Big].
    \end{split}
    \label{eq_hg_topological_op}
\end{equation}
In terms of the internal dressed-site ordering in \cref{fig_dressedsite}, a corner operator such as $\Xcorner_{\vecsite,+\!\latvec[y],+\!\latvec[z]}^{\latvec[x]}$ reads
\begin{equation}
    \label{eq_SU2_xoperator}
    \begin{split}
          & \Xcorner_{\vecsite,+\!\latvec[y],+\!\latvec[z]}^{\latvec[x]}
        {=}\sum_{\nu}\tgenerator^{\nu}_{\vecsite,+\!\latvec[x]}
        \sum_{\alpha,\beta}\frac{\pauli^{\nu}_{\alpha,\beta}}{2\iu}\,\rishon_{\vecsite,+\!\latvec[y]}^{\beta}\rishon_{\vecsite,+\!\latvec[z]}^{\alpha, \dagger} \\
        = & \sum_{\nu,\alpha,\beta}
        \frac{\pauli^{\nu}_{\alpha,\beta}}{2\iu}\,
        \id_{\vecsite,-\!\latvec[x]}\!\otimes\!
        \id_{\vecsite,-\!\latvec[y]}\!\otimes\!
        \id_{\vecsite,-\!\latvec[z]}\,\otimes                                                                                                                   \\
          & \qquad\qquad\qquad\qquad\otimes\,
        \tgenerator^{\nu}_{\vecsite,+\!\latvec[x]}\!\otimes\!
        \rishon^{\beta}_{\vecsite,+\!\latvec[y]}\!\otimes\!
        \rishon^{\alpha,\dagger}_{\vecsite,+\!\latvec[z]}.
    \end{split}
\end{equation}
Similarly, we introduce a $\pauli$-dressed four-body (plaquette) operator $\Psplaq^{\nu}_{\vecsite,j,k}$$\,=\Tr[(\pauli^{\nu}/2)\,\Apara_{\vecsite,j,k}]$:
\begin{equation}
    \begin{split}
        \Psplaq^{\nu}_{\vecsite,j,k} &
        =\Ycorner^{\nu}_{\vecsite,+\latvec[j],+\latvec[k]}
        \corner_{\vecsite+\latvec[j],+\latvec[k],-\latvec[j]}\times                                                \\
                                     & \quad\times\corner_{\vecsite+\latvec[j]+\latvec[k],-\latvec[j],-\latvec[k]}
        \corner_{\vecsite+\latvec[k],-\latvec[k],+\latvec[j]}.
    \end{split}
    \label{eq_sigma_plaquette}
\end{equation}
By doing so, we can express the magnetic operator of \cref{eq_magnetic_field} as
\begin{equation}
    \magn^{\nu}_{\vecsite,i}=-\iu
    \qty(\Psplaq^{\nu}_{\vecsite,j,k}-\Psplaq^{\nu\dagger}_{\vecsite,j,k}),\quad(i,j,k)\text{ cyclic}.
\end{equation}
Correspondingly, the $\ttheta^{2}$ term of \cref{eq_topological_op} is written as the sum (over color indices $\nu$) of four products of two $\Psplaq$ plaquette operators acting on the same four sites:
\begin{equation}
    \begin{split}
        \sum_{\nu}\!\qty[\magn^{\nu}_{\vecsite,i}]^{2}\!\!\!=\!\!
        \sum_{\nu}\!\Big[\!\Psplaq^{\nu}\Psplaq^{\nu\dagger}\!+\!\Psplaq^{\nu\dagger}\Psplaq^{\nu}\!-\!\Psplaq^{\nu}\Psplaq^{\nu}\!-\!\Psplaq^{\nu\dagger}\Psplaq^{\nu\dagger}\Big].
    \end{split}
    \label{eq_B2_pieces}
\end{equation}
For unitary links, the four pieces combine into a function of the plaquette alone, $\sum_{\nu}(\magn^{\nu}_{\vecsite,i})^{2}\!=\!4\!-\!(\Apara^{\square}_{\vecsite,j,k})^{2}$, with $\sum_{\nu}\Psplaq^{\nu}\Psplaq^{\nu\dagger}=1-(\Apara^{\square}_{\vecsite,j,k})^{2}/4$.
However, since the truncated links we rely on are not unitary, we must keep all four terms in \cref{eq_B2_pieces}.
Nevertheless, since corner operators on different sites commute, every piece in \cref{eq_B2_pieces} is again a four-body plaquette term built on composite corners (each of the four sites) such as $\corner\corner$, $\corner\corner^{\dagger}$, $\corner^{\dagger}\corner$ or $\sum_{\nu}\Ycorner^{\nu}\Ycorner^{\nu}$, $\sum_{\nu}\Ycorner^{\nu}\Ycorner^{\nu\dagger}$, $\sum_{\nu}\Ycorner^{\nu\dagger}\Ycorner^{\nu}$.
For instance:
\begin{equation}
    \begin{split}
         & \Psplaq^{\nu}_{\vecsite,j,k}\Psplaq^{\nu\dagger}_{\vecsite,j,k}
        =(\Ycorner^{\nu}_{\vecsite,+\latvec[j],+\latvec[k]}\Ycorner^{\nu\dagger}_{\vecsite,+\latvec[j],+\latvec[k]})\times                      \\
         & \qquad \times (\corner_{\vecsite+\latvec[j],+\latvec[k],-\latvec[j]}\corner_{\vecsite+\latvec[j],+\latvec[k],-\latvec[j]}^{\dagger})
        \times                                                                                                                                  \\
         & \qquad\times (\corner_{\vecsite+\latvec[j]+\latvec[k],-\latvec[j],-\latvec[k]}
        \corner_{\vecsite+\latvec[j]+\latvec[k],-\latvec[j],-\latvec[k]}^{\dagger})\times                                                       \\
         & \qquad\times (\corner_{\vecsite+\latvec[k],-\latvec[k],+\latvec[j]}\corner_{\vecsite+\latvec[k],-\latvec[k],+\latvec[j]}^{\dagger}).
    \end{split}
    \label{eq_product2P}
\end{equation}
All the dressed-site operators $\obs$ introduced so far must be projected onto the SU(2)-gauge-invariant singlet basis.
For every $\nu\in \{x,y,z\}$ and $\vecsite$, the gauge-invariant operators are $\obs_{\rm{GI}}=\gaugeproj^{\dagger}\cdot \obs \cdot \gaugeproj$, where $\gaugeproj$ projects onto the kernel of the dressed-site Gauss-law operator:
\begin{equation}
    \gaussop^{\nu}_{\vecsite}\gaugeproj=\sum_{k=x,y,z}
    \qty[\tgenerator_{\vecsite, +\!\latvec[k]}^{\nu}+\tgenerator_{\vecsite,-\!\latvec[k]}^{\nu}]\gaugeproj=0.
    \label{eq_gauss_law_dressed}
\end{equation}
In the SU(2) hardcore-gluon truncation ($\jmax\!=\!1/2$), each 3D dressed site has 51 gauge-invariant states.
Larger gauge truncations give larger dressed-site bases \cite{Magnifico2025TensorNetworksLattice} and longer expressions for \cref{eq_plaquette_hg2,eq_hg_topological_op}; their construction is automated in the \textrm{edlgt} library \cite{Cataldi2026EdlgtExactDiagonalization}.

\section{\texorpdfstring{Truncation of the $\ttheta^{2}$ term}{Truncation of the theta-squared term}}
\label{sec_truncation}
At leading order in strong coupling, where the ground state at small $\ttheta$ is the electric vacuum, the cutoff already changes the $\ttheta^{2}$ term on plaquettes with a link at the cutoff.
For unitary links, $\sum_{\nu}\avg{(\magn^{\nu}_{\vecsite,i})^{2}}=4-\avg{(\Apara^{\square}_{\vecsite,j,k})^{2}}=3$ on every plaquette with at least one link in the irrep $\spin=0$, which makes the plaquette uniformly distributed over the group.
With truncated links, the same holds as long as $\spin+1/2\leq\jmax$ on all four links, so $\magn$ does not exceed the cutoff.
If instead one link is at the cutoff, $\spin=\jmax$, and the others are empty, only the component that lowers this link to $\jmax-1/2$ remains, a fraction $\jmax/(2\jmax+1)$ of the norm, and
\begin{equation}
    \sum_{\nu}\avg{\big(\magn^{\nu}_{\vecsite,i}\big)^{2}}=\frac{3\jmax}{2\jmax+1},
    \label{eq_B2_cutoff}
\end{equation}
\idest\ $3/4$ for $\jmax=1/2$ and $1$ for $\jmax=1$\footnote{Notice that, for $\jmax\to\infty$, it tends to $3/2$ and not to $3$, since a link at the cutoff always loses the part that raises it, which then carries half of the norm; such links, however, cost an electric energy of order $\jmax^{2}$ and leave the low-energy spectrum.}.
Since our model has periodic boundary conditions, we can consider a straight flux line that winds around the periodic cube, with two links in the irrep $\spin$ and eight plaquettes containing one of them.
Its energy relative to the vacuum, at leading order in strong coupling and up to order $\ttheta^{2}$, is
\begin{equation}
    \frac{\coupling^{2}}{\lspace}\qty[\spin(\spin+1)\qty(1-\frac{4}{3}\ttheta^{2})-12\,\frac{\jmax+1}{2\jmax+1}\,\ttheta^{2}\,\delta_{\spin,\jmax}].
    \label{eq_line_energy}
\end{equation}
The first term contains the electric energy and the linear $\theta$-term at second order, which at each of the two sites of the line creates a loop of four $\spin=1/2$ links, with squared amplitude $(\coupling^{2}\ttheta/\lspace)^{2}\,\spin(\spin+1)$ and energy $3\coupling^{2}/2\lspace$, and vanishes on the vacuum.
The second term is the difference between \cref{eq_B2_cutoff} and $3$ on the eight plaquettes and exists only for lines at the cutoff.
Of all winding lines, these are therefore the first to reach the energy of the vacuum, at $\ttheta=\sqrt{3/40}\simeq0.27$ for $\jmax=1/2$, $0.43$ for $\jmax=1$, and $0.55$ for $\jmax=3/2$; without the second term, all lines would reach it at $\ttheta=\sqrt{3}/2\simeq0.87$, where the expansion in $\ttheta$ is no longer controlled.
Two diagonally opposite lines share no plaquette and have twice this energy, which for $\jmax=1/2$ is the law $(3/2-20\ttheta^{2})\,\coupling^{2}$ of \cref{fig_levels}.

\section{\texorpdfstring{Small-$\theta$ expansion}{Small-theta expansion}}
\label{sec_small_theta}
\begin{figure}
    \centering
    \includegraphics[width=\columnwidth]{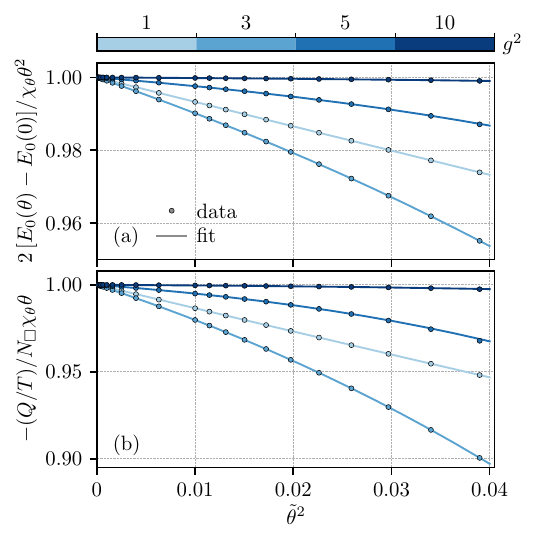}
    \caption{Small-$\theta$ expansion of the SU(2) ground state at the gauge couplings $\coupling^{2}$ of \cref{fig_observables} (color bar), against $\ttheta^{2}$ for $0.01\leq\ttheta\leq0.2$: (a)~ground-state energy per plaquette and (b)~topological charge, divided by their leading terms in $\theta$. Points: data; lines: the fit described in the text, which also gives $\topsusc$.}
    \label{fig_small_theta}
\end{figure}

In the continuum, the vacuum energy density is expanded as
$E(\theta)=\tfrac12\topsusc\theta^{2}\,[1+\btwo\theta^{2}+\mathcal{O}({\theta^{4}})]$, so that $\topcharge/(\Ttime V)=-\topsusc\theta\,[1+2\btwo\theta^{2}+\dots]$, and $\btwo<0$ has been found for all $N$~\cite{Bonati2016ThetaDependenceSU3,Bonanno:2020hht}.
\Cref{fig_small_theta} shows $\Eplaq(\ttheta)-\Eplaq(0)$ and $-(\topcharge/\Ttime)/\coupling^{2}$, divided by their leading terms, for $\ttheta\le0.2$, below $\tstar$.
At all couplings, both ratios fall below $1$, at first linearly in $\ttheta^{2}$, so that $\btwo<0$.
Fitting $-\topcharge/\Ttime$ for $\ttheta\leq0.15$ with an odd polynomial of degree $7$ in $\ttheta$, we find $(8\pi^{2})^{2}\btwo=-0.68$, $-0.94$, $-0.22$, and $-0.015$ for $\coupling^{2}=1$, $3$, $5$, and $10$; a fit of the energy gives the same values within $0.5\%$.
This fit, integrated for the energy, describes both ratios up to $\ttheta=0.2$ at all couplings (lines in \cref{fig_small_theta}), but not close to the first level crossing.
At strong coupling, $\topsusc$ approaches $3\coupling^{2}/64\pi^{4}\lspace$, the value of the $\ttheta^{2}$ term in the electric vacuum, and $|\btwo|$ decreases.
In units of $\theta$, $|\btwo|$ lies between $2.5\times10^{-6}$ and $1.5\times10^{-4}$, far below the continuum value $|\btwo|=0.0216(15)$ of SU(3)~\cite{Bonati2016ThetaDependenceSU3}.
On a single cube at strong coupling, these values are not expected to agree quantitatively with the continuum; only the sign is meaningful.

\section{Flux-parity sectors}
\label{sec_center}
\begin{figure}
    \centering
    \includegraphics[width=\columnwidth]{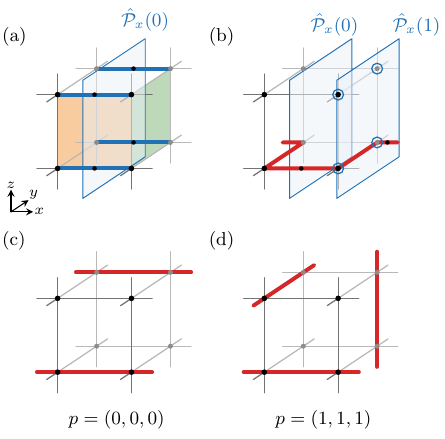}
    \caption{%
        Flux-parity sectors on the periodic $2\!\times\!2\!\times\!2$ lattice.
        Dots are sites and gray lines are links; the stubs at the faces are the two halves of the links that close the lattice periodically.
        Small dots mark where a link crosses a plane.
        (a)~$\fluxparop_{x}(0)$ [\cref{eq_flux_parity}] acts on the four links (blue) that cross the plane between the layers $\site[x]=0$ and $1$; a plaquette in a plane that contains $\latvec[x]$ (orange) holds two of them; a plaquette orthogonal to $\latvec[x]$ (green) holds none.
        (b)~Gauss's law: a line of $\spin=1/2$ flux (red) that enters the layer $\site[x]=1$ (circled sites) through one plane leaves it through the other, so that $\fluxparop_{x}(0)=\fluxparop_{x}(1)$.
        (c)~A diagonal pair of winding lines along $x$, in the trivial sector: one of the six states that cross the vacuum at $\tstar\simeq0.27$.
        (d)~Three winding lines along $x$, $y$, and $z$ that share no plaquette, in the sector $\fluxpar=(1,1,1)$.}
    \label{fig_flux_parity}
\end{figure}

For each direction $k\in\qty{x,y,z}$ and each layer $c$ of sites, we can define the flux-parity operator
\begin{equation}
    \fluxparop_{k}(c)=\prod_{\vecsite:\,\site[k]=c}(-1)^{2\linkspin_{\vecsite,+\latvec[k]}},
    \label{eq_flux_parity}
\end{equation}
where $\linkspin_{\vecsite,+\latvec[k]}$ is the spin irrep of the link from $\vecsite$ to $\vecsite+\latvec[k]$, $\linkspin\ket{\spin,\mL,\mR}=\spin\ket{\spin,\mL,\mR}$.
The product runs over the links that cross the plane between the layers $\site[k]=c$ and $c+1$ (see \cref{fig_flux_parity}(a)), and $(-1)^{2\linkspin}=\pm1$ on a link with integer (half-integer) spin, so that $\fluxparop_{k}(c)$ has the eigenvalues $(-1)^{\fluxpar_{k}}$, with $\fluxpar_{k}\in\qty{0,1}$ the parity of the number of links with half-integer spin that cross the plane.

The electric fields are diagonal in the link spins.
A parallel transporter changes the spin of its link by $\pm1/2$ (see \cref{eq_parallel_transporter}), so $\fluxparop_{k}(c)$ anti-commutes with the parallel transporters of the links in \cref{eq_flux_parity} and commutes with all others.
Every plaquette contains two of these links or none (see \cref{fig_flux_parity}(a)), since a plaquette in a plane that contains $\latvec[k]$ has two links along $\latvec[k]$, both leaving the same layer, and a plaquette orthogonal to $\latvec[k]$ has none.
The two signs cancel in every plaquette operator, $\Apara^{\square}$ as well as $\magn^{\nu}$ (see \cref{eq_plaquette,eq_magnetic_field}), and every term of the Hamiltonian in \cref{eq_hamiltonian} commutes with $\fluxparop_{k}(c)$.

Gauss's law in \cref{eq_gauss_law} couples the six links at a site to a singlet, which requires an even number of them to carry half-integer spin: on physical states, the product of $(-1)^{2\linkspin}$ over the six links at any site is $\id$.
Multiplying this identity over the sites of the layer $\site[k]=c+1$, every link within the layer appears twice and the product reduces to $\fluxparop_{k}(c)\,\fluxparop_{k}(c+1)=\id$, \idest\ $\fluxparop_{k}(c+1)=\fluxparop_{k}(c)$ (see \cref{fig_flux_parity}(b)).

The three parities $\fluxpar=(\fluxpar_{x},\fluxpar_{y},\fluxpar_{z})$ label eight sectors, the electric-flux sectors of SU(2) on the torus~\cite{tHooft1979PropertyElectricMagnetic}.
On the $2\!\times\!2\!\times\!2$ lattice with $\jmax=1/2$, the trivial sector $\fluxpar=(0,0,0)$ has $2\,034\,379$ gauge-invariant states, each sector with one odd parity $1\,728\,484$, each sector with two $1\,539\,576$, and the sector $(1,1,1)$ has $1\,412\,480$.
All results of the main text are in the trivial sector, which contains the electric vacuum and the pairs of parallel winding flux lines of the first crossing (see \cref{fig_flux_parity}(c)).
A single winding line has odd parity along its direction; three winding lines, one along each direction, lie in the sector $(1,1,1)$ (see \cref{fig_flux_parity}(d)).
We also computed the lowest energy of the odd sectors.
At $\coupling^{2}=10$, it lies below that of the trivial sector only for $\ttheta$ in $0.266$--$0.276$ (one odd parity), $0.314$--$0.337$ (three), and $1.07$--$1.20$ (two), at $\coupling^{2}=5$ in $0.282$--$0.297$, $0.315$--$0.348$, and $1.09$--$1.20$, and at $\coupling^{2}=3$ in $1.11$--$1.20$, by less than $0.07\,\coupling^{2}/\lspace$; at $\coupling^{2}=1$, this does not happen up to $\ttheta=1.5$.

\section{Comparison with U(1) gauge theory}
\label{sec_u1}
\begin{figure*}
    \includegraphics[width=1\textwidth]{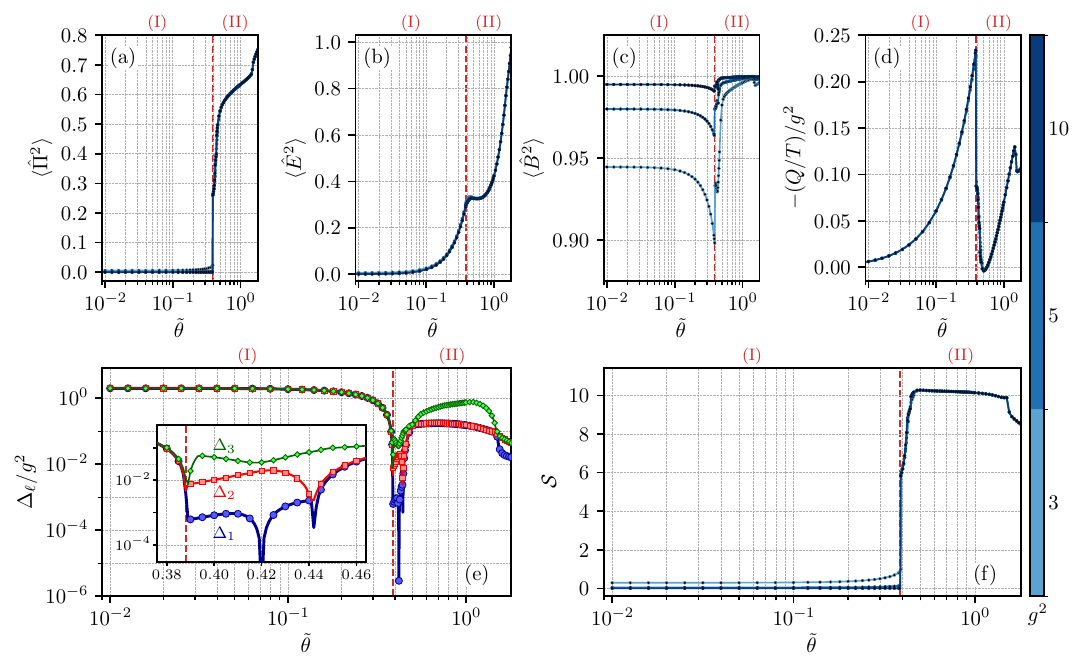}
    \caption{Ground-state observables, energy gaps, and entanglement entropy of the compact U(1) LGT with the $\theta$-term of \cref{eq_hamiltonian_u1} on the $2\!\times\!2\!\times\!2$ lattice in PBC, at the truncation $|\elmom_{\vecsite,i}|\le1$, as functions of $\ttheta$ for the gauge couplings $\coupling^{2}=3$, $5$, and $10$ (color bar): (a)~canonical electric energy $\avg{\momsq}$ per link, (b)~physical electric energy $\avg{\elensq}$ per link, (c)~magnetic energy $\avg{\magsq}$ per plaquette ($1$ in the electric vacuum), (d)~topological charge per unit time, $-(\topcharge/\Ttime)/\coupling^{2}$, in units of $1/\lspace$, (e)~the three lowest gaps $\Delta_{\ell}$ ($\ell=1,2,3$) of the zero-momentum sector at $\coupling^{2}=10$, in units of $\coupling^{2}$, with the same gaps near $\tstar$ in the inset, and (f)~von Neumann entanglement entropy $\entropy$ of two neighboring sites in the ground state, which has zero momentum at every computed point.
    In (a), (b), and (d), the lines for $\coupling^{2}=3$, $5$, and $10$ nearly coincide.
    Red dashed line: the first level crossing at $\coupling^{2}=10$, at $\tstar\simeq0.39$, between the regimes (I) and (II). We omit $\coupling^{2}=1$, which lies close to the bulk phase transition of compact U(1)~\cite{Torres:2024dpp}; pure SU(2) has no such transition.}
    \label{fig_u1}
\end{figure*}
To compare the SU(2) results with the ones of an Abelian theory, we apply route one of the companion paper~\cite{Rosanowski2026ContinuumLimitTheta} to the compact U(1) LGT on the same lattice, with the following Hamiltonian:
\begin{equation}
    \ham=\frac{\coupling^{2}}{2\lspace}\!\sum_{\vecsite,i}\!\big(\elmom_{\vecsite,i}+2\ttheta\sin\plaqangle_{\vecsite,i}\big)^{2}+\frac{1}{\coupling^{2}\lspace}\!\sum_{\vecsite,j<k}\!\big(1-\cos\plaqangle_{\vecsite,j,k}\big),
    \label{eq_hamiltonian_u1}
\end{equation}
where $\elmom_{\vecsite,i}$ has integer eigenvalues and $\plaqangle_{\vecsite,j,k}$ is the angle of the plaquette with corner $\vecsite$ in the $(j,k)$ plane, $\Apara^{\square}_{\vecsite,j,k}=\exp(\iu\plaqangle_{\vecsite,j,k})$.
As in \cref{eq_hamiltonian}, the plaquette orthogonal to $\latvec[i]$, $\plaqangle_{\vecsite,i}\equiv\plaqangle_{\vecsite,j,k}$ with $(i,j,k)$ cyclic, is paired with the link leaving $\vecsite$ along $\latvec[i]$, and $2\sin\plaqangle_{\vecsite,i}$ takes the place of $\magn^{\nu}_{\vecsite,i}$.
We use the minimal electric truncation $|\elmom_{\vecsite,i}|\le1$, with dressed-site dimension $\dloc=141$~\cite{Magnifico2025TensorNetworksLattice}, in the sector without winding electric flux, which has $146\,343$ gauge-invariant states.
The observables are those of \cref{eq_observables,eq_QT} without the color index; the magnetic energy per plaquette, $\avg{\magsq}=(1/2\Nplaqs)\sum_{\vecsite,j<k}\avg{2-\Apara^{\square}_{\vecsite,j,k}-\hc}=1-\avg{\cos\plaqangle}$, is $1$ in the electric vacuum\footnote{The companion paper in \cite{Rosanowski2026ContinuumLimitTheta} normalizes $\avg{\momsq}$ and $\avg{\elensq}$ per plaquette, with $1/2\Nplaqs$, which gives half of the values shown here.}.

At strong coupling, the two regimes of SU(2) appear again (see \cref{fig_u1}).
(I)~At $\coupling^{2}=10$, the ground state is the electric vacuum up to the first level crossing, at $\tstar\simeq0.39$, with $\avg{\elensq}=2\ttheta^{2}$ and $-(\topcharge/\Ttime)/\coupling^{2}=6\ttheta/\pi^{2}$ from the $\ttheta^{2}$ term alone (for SU(2), $3\ttheta^{2}$ and $9\ttheta/\pi^{2}$).
(II)~At $\tstar$, a level crossing makes $\avg{\momsq}$ jump from $2\times10^{-4}$ to $0.26$, and the topological charge drops from $0.24$ to $0.09$.
At leading order in strong coupling, the argument that leads to \cref{eq_line_energy} gives the energy $\coupling^{2}(1-6\ttheta^{2})/\lspace$, relative to the vacuum, for a straight winding line with $|\elmom|=1$; it vanishes at $\ttheta\simeq0.41$, close to $\tstar$, and the sector without winding flux contains pairs of such lines with opposite orientations.
As for SU(2), part of this effect comes from the cutoff: on the eight plaquettes of the line, $\avg{\sin^{2}\plaqangle}$ is $1/4$ instead of $1/2$, since $\sin\plaqangle$ cannot take the excited link beyond $|\elmom|=1$.
Beyond $\tstar$, $\avg{\momsq}$ rises further, to $0.50$ at $\ttheta=0.46$, and the ground state changes again at $\ttheta\simeq0.42$ and $0.44$.
The linear $\theta$-term then compensates the $\ttheta^{2}$ part almost entirely: for $0.46\le\ttheta\le0.58$, the topological charge stays below $0.02\,\coupling^{2}/\lspace$ in magnitude and changes sign twice, while for SU(2) the compensation reaches $90\%$.
Near $\ttheta=1.5$, the topological charge drops by $20\%$, while $\avg{\momsq}$ rises from $0.67$ to $0.71$.

\Cref{fig_u1}(e) and (f) show the energy gaps and the entanglement entropy, the U(1) counterparts of \cref{fig_levels,fig_entropy}.
At $\coupling^{2}=10$, the three lowest gaps close together at $\tstar$, as for SU(2).
Just beyond $\tstar$, the ground state consists mainly ($55\%$) of diagonal pairs of winding lines with opposite orientations.
The ground state remains nearly degenerate up to $\ttheta\simeq0.44$.
Then the first gap opens and reaches $0.17\,\coupling^{2}$ at $\ttheta\simeq0.7$, while for SU(2) it stays below $10^{-2}\coupling^{2}$.
The entropy jumps from $0.01$ to $5.8$ bits at $\tstar$ and stays close to $10$ bits for $0.45\leq\ttheta\leq1.5$, while for SU(2), whose dressed site is smaller, it reaches $8$ bits.

As $\coupling$ decreases, the vacuum regime again ends in a smooth rearrangement.
For U(1), this happens at a smaller $\coupling$ than for SU(2): at $\coupling^{2}=5$ there is still a level crossing at $\ttheta\simeq0.39$, while at $\coupling^{2}=3$ the change is smooth, in a narrow interval around the same value.
\end{document}